\documentclass[10pt,aps,prd,preprintnumbers,showpacs,nofootinbib,notitlepage,twocolumn,superscriptaddress]{revtex4-1}

\usepackage{amsmath, amssymb,braket}
\usepackage[dvipsnames]{xcolor}
\usepackage{color}
\usepackage{listings}
\usepackage{float}
\usepackage{graphicx}
\usepackage{subfigure}
\usepackage{natbib}
\usepackage{adjustbox}
\usepackage{xspace}
\usepackage{lipsum}
\usepackage{tikz}
\usetikzlibrary{shapes,arrows}
\usepackage[compat=1.1.0]{tikz-feynman}
\usepackage[colorlinks=true
,urlcolor=blue
,anchorcolor=blue
,citecolor=blue
,filecolor=blue
,linkcolor=red
,menucolor=blue
,hyperfootnotes=false,
,linktocpage=true
,pdfproducer=medialab
,pdfa=true
]{hyperref}
\usepackage{fontawesome}

\lstdefinestyle{python}{
  language=Python,
  basicstyle=\small\ttfamily,
  keywordstyle=\color{MidnightBlue}\bfseries,
  stringstyle=\color{BrickRed},
  commentstyle=\color{OliveGreen}\itshape,
  showstringspaces=false,
  breaklines=true,
  frame=single,
  rulecolor=\color{black!30},
  backgroundcolor=\color{black!3},
  xleftmargin=2pt,
  xrightmargin=2pt,
  aboveskip=6pt,
  belowskip=6pt,
  morekeywords={self,as},
  columns=flexible,
}

\newcommand\orcid[1]{\href{http://orcid.org/#1}{\adjustbox{trim={-.15\width} {0\height} {-.15\width} {0\height},clip}{\includegraphics[height=10pt]{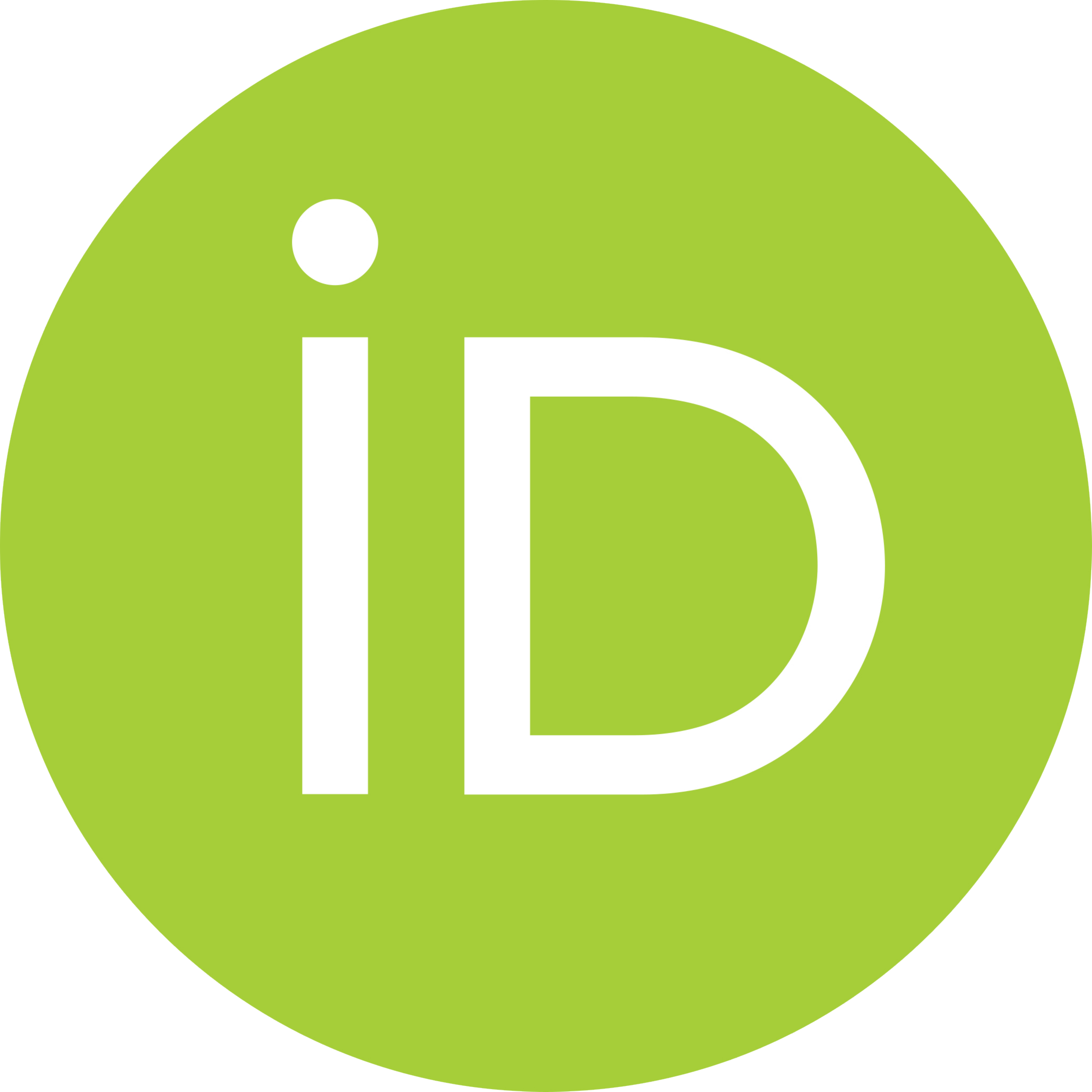}}}}
\newcommand{\githubmaster}{\href{https://github.com/hongwanliu/DarkHistory/tree/CLASS_interface}{\faGithub}\xspace}
\newcommand{\n}{\nonumber \\}

\def\DH{\textsc{DarkHistory}\xspace}

\defcitealias{paperII}{Paper~II}
\defcitealias{paperIII}{Paper~III}

\begin{document}

\title{A unified framework for exotic injections on the cosmic microwave background I. \\
A novel treatment for spectral distortions after reionization}

\preprint{MIT-CTP/6162}
\preprint{CERN-TH-2026-309}
\author{Wenzer Qin\orcid{0000-0001-7849-6585}}
\affiliation{Center for Cosmology and Particle Physics, Department of Physics, New York University, New York, NY 10003, USA}
\author{Vivian Poulin\orcid{0000-0002-9117-5257}}
\affiliation{Laboratoire Univers \& Particules de Montpellier (LUPM), CNRS \& Universit\'e de Montpellier (UMR-5299), Place Eug\`ene Bataillon, F-34095 Montpellier Cedex 05, France}
\affiliation{Theoretical Physics Department, CERN, CH-1211 Geneva 23, Switzerland}
\author{Tracy R.~Slatyer\orcid{0000-0001-9699-9047}}
\affiliation{Center for Theoretical Physics -- a Leinweber Institute, Massachusetts Institute of Technology, Cambridge, MA 02139, USA}
\begin{abstract}
    \noindent This article is the first in a series developing a unified framework for predicting the effects of exotic energy injection on cosmic microwave background (CMB) anisotropies and spectral distortions. 
    We calculate the post-reionization ($1+z < 4$) spectral distortions of the cosmic microwave background (CMB) resulting from exotic energy injection. 
    At these late times, when the universe is fully ionized and relatively less dense, only a few processes are relevant for the cooling of electrons and photons, and the cooling timescales can be comparable to or slower than the expansion rate of the universe.
    As such, some of the assumptions integral to previous exotic energy deposition codes begin to fail.
    We therefore furnish the \DH code with a new pipeline that extends the spectral distortion and exotic heating calculation to present times.
    We validate this new pipeline against \DH up to injection energies of 100~GeV in overlapping regimes of validity.
    The new branch of \DH is publicly available on GitHub \githubmaster.
\end{abstract}

\maketitle

\section{Introduction}

The fundamental nature of dark matter remains a major open question of particle physics and cosmology.
Many well-motivated dark matter candidates predict energy injection into Standard Model particles through the form of e.g. annihilation of weakly-interacting massive particles, decay of axions and axion-like particles, and accretion/evaporation of primordial black holes~\cite{AliHaimoud:2016mbv,Stocker:2018avm}, among other models.
The energy injected by these processes may then eventually be deposited into electromagnetic observables, and therefore be measured or constrained through data from 21\,cm cosmology \cite{Valdes:2012zv,Evoli:2014pva,Poulin:2016anj,Lopez-Honorez:2016sur,Facchinetti:2023slb,Sun:2023acy}, the Lyman-$\alpha$ forest~\cite{Diamanti:2013bia,Evoli:2014pva,Lopez-Honorez:2016sur,Liu:2016cnk,Liu:2018uzy,Liu:2020wqz}, or the cosmic microwave background (CMB) power spectrum~\cite{Chen:2003gz,Padmanabhan:2005es,Zhang:2007zzh,Slatyer:2009yq,Galli:2009zc,Finkbeiner:2011dx,Slatyer:2012yq,Galli:2013dna,Slatyer:2015jla,Slatyer:2015kla,Slatyer:2016qyl,Poulin:2016anj,Acharya:2019uba,Cang:2020exa,Xu:2024vdn} and blackbody spectrum~\cite{Chluba:2013vsa,Chluba:2015hma,Ali-Haimoud:2015pwa,Bolliet:2020ofj,Acharya:2018iwh,Liu:2023nct}.

There exist a number of public tools for calculating the impact of exotic energy injection on various aspects of the CMB. 
For example, \textsc{spectroxide}~\cite{Baker:2026xtc} and public adaptations of \textsc{CosmoTherm}~\cite{Chluba:2011hw,Chluba:2013vsa,Lucca:2019rxf} calculate the CMB spectral distortions but without treatment of atomic line contributions and with limited functionality for exotic energy injection. \DH~\cite{Liu:2019bbm,Liu:2023fgu,Liu:2023nct} allows for more flexible forms of exotic energy injection and computes the cosmic thermal history and spectral distortions for redshifts $4 < 1+z < 3000$, but does not calculate the CMB power spectrum.
Finally, \textsc{ExoCLASS}~\cite{Stocker:2018avm} focuses on calculating the CMB power spectrum also using more flexible inputs for energy injection, but does not calculate spectral distortions.
Due to the lack of a single tool for treating all of these observables in the presence of exotic energy injection, joint studies of the CMB power spectrum and spectral distortions for constraining new physics have been limited in scope~\cite{Lucca:2019rxf,Poulin:2016anj}.

In this series of papers, we establish a unified framework for calculating the CMB power spectrum and spectral distortions across all redshifts in the presence of any exotic energy injection.
This first work focuses on calculating the CMB spectral distortion from the lowest redshifts ($1+z < 4$), which had been neglected by all previous works to our knowledge.
Some prior work had argued that these contributions were likely to be small~\cite{Liu:2023nct}; however, with our refined treatment, we find that the size of post-reionization distortions is significant and even comparable to the contributions from earlier redshifts (i.e. $4 < 1+z < 3000$) for dark matter decaying to $e^+ e^-$ pairs.
For dark matter models near existing CMB power spectrum limits, this channel was also shown to predict the largest spectral distortion signals~\cite{Liu:2023nct}; hence, an accurate calculation of missing low-redshift contributions is imperative if one wishes to use future CMB data to claim a detection or constraint on such dark matter models. 

We do caution that at such low redshifts, the signal from exotic energy injections is anisotropic and inhomogeneous, and there may well be a contribution from local sources at $z=0$ that is essentially a classic indirect detection signal. In this work we focus on computing the monopole contribution, to allow directly combining this term with the distortion from higher redshifts.

At such low redshifts, both hydrogen and helium are fully ionized to a good approximation.
As such, we can safely assume that the main energy loss mechanisms available are
\begin{itemize}
    \item for photons: redshifting, Compton scattering, and pair production on H/He gas;

    \item for electrons: redshifting, inverse Compton scattering (ICS), and heating.
\end{itemize}
Compared to \DH for photon cooling, we neglect photoionization, photon-photon scattering, and pair production on the CMB; the former because of the assumption of full ionization and the latter because these processes are only important at very high energies at low redshifts.
Compared to \DH for electron cooling, we neglect collisional excitation and ionization, again because of the assumption of full ionization. Photon-photon scattering and pair production give rise to photon cooling times longer than $10\times$ the Hubble time for all energies below $10^{12}$~eV (e.g.~\cite{Slatyer:2009yq}) for $1 + z < 10$, which covers the full range considered in this work.
We explicitly verify agreement with \DH up to energies as high as 100~GeV, confirming that these processes are not important in our redshift-energy range of interest.

Moreover, \DH and its precursor codes, as well as tools like \textsc{ExoCLASS} that employ pre-computed data from those codes, were designed to work well in the regime where electron cooling processes are orders of magnitude faster than redshifting.
Therefore, the calculation of electron energy deposition could be simplified by assuming electrons lose all of their energy within a timestep.
At low redshift, this assumption begins to fail, and existing tools must be significantly restructured to track the spectrum of propagating electrons across time steps.

The methods described in this work are available in the \href{https://github.com/hongwanliu/DarkHistory/tree/CLASS_interface}{\texttt{CLASS\_interface}} branch of the \DH code and have been validated for injected electrons with energies of $10^3 \lesssim E_e \lesssim 10^{11}$~eV.
In companion works, we will present our new code package, which combines aspects of \textsc{CLASS}~\cite{Lucca:2019rxf,Stocker:2018avm}, \DH~\cite{Liu:2019bbm,Liu:2023fgu,Liu:2023nct}, and the calculation described here (hereafter known as \citetalias{paperII}) and show constraints on exotic energy injection from jointly analyzing the CMB power spectrum and spectral distortions (hereafter referred to as \citetalias{paperIII}).

The remainder of this manuscript is structured as follows.
In Section~\ref{sec:Ee_transfer}, we describe how to solve for the energy of an electron cooling after reionization, as well as the spectra of secondary photons resulting from electron cooling processes.
In Section~\ref{sec:pipeline}, we outline the full pipeline for calculating the post-reionization spectral distortions and validate this pipeline against the \DH code in overlapping regimes of validity.
We then show examples of the resulting spectral distortions from dark matter decaying to $e^+ e^-$ pairs in Section~\ref{sec:examples}.
Finally, we conclude in Section~\ref{sec:conclusion}.
Throughout this work, we use natural units where $c=\hbar=k_\mathrm{B}=1$.

\section{Electron energy loss}
\label{sec:Ee_transfer}

\begin{figure*}
    \centering
    \includegraphics[width=0.9\linewidth]{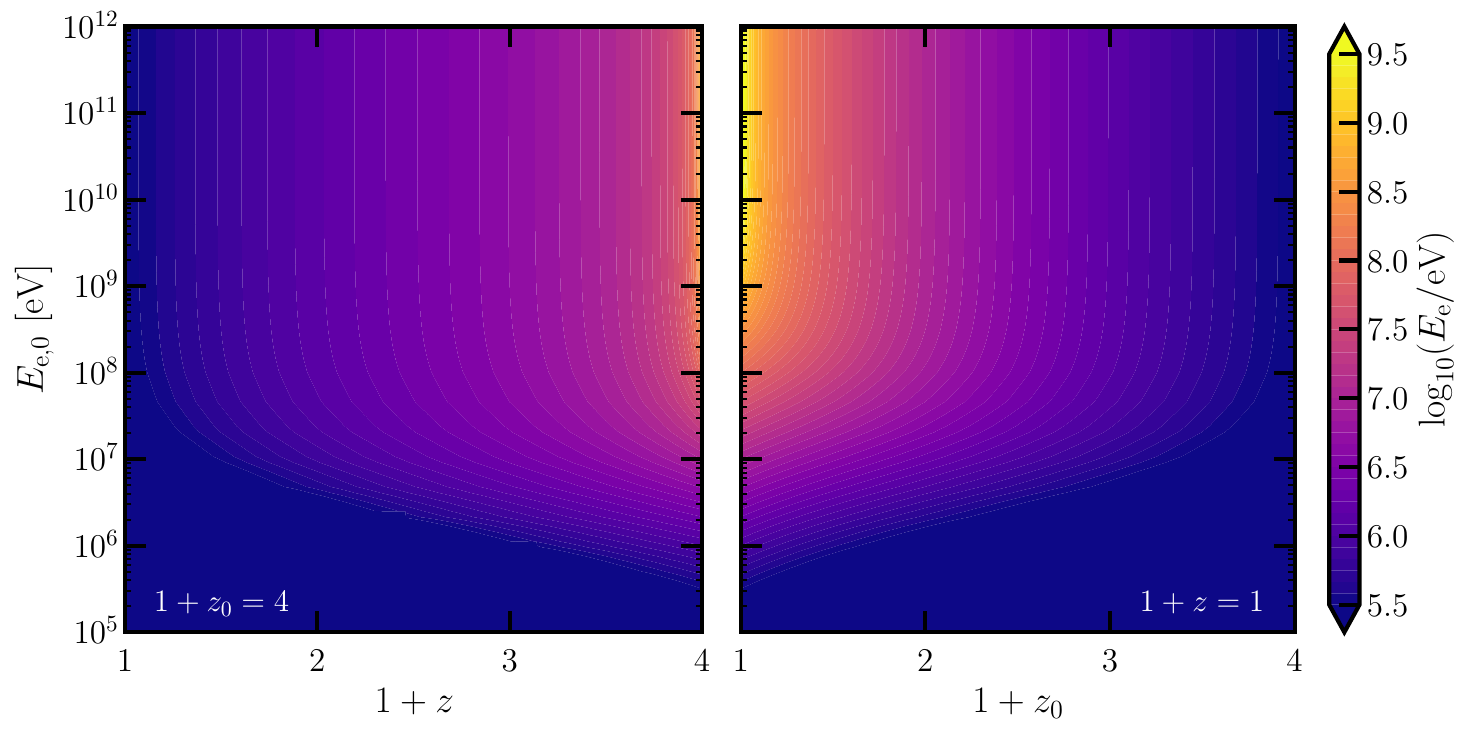}
    \caption{
        Contours of the electron energy transfer function, $E_e (E_{e,0}, z_0, z)$. 
        The left panel takes a fixed injection redshift, $1+z_0 = 4$, and shows the transfer function across different deposition redshifts.
        The right panel takes a fixed deposition redshift, $z = 0$, and shows the transfer function across different injection redshifts.
    }
    \label{fig:Ee_transfer}
\end{figure*}
Given an electron with some kinetic energy $E_{e,0}$ at some initial redshift $z_0$, we would like to calculate how much energy the electron has at a later redshift $z$, e.g. $E_e (E_{e,0}, z_0, z)$. 
We will refer to this last quantity as the \textit{electron energy transfer function}.
Throughout this manuscript, when referring to the electron's energy, we refer specifically to its kinetic energy (e.g. not including mass energy) unless otherwise specified.
Moreover, we assume throughout (unless otherwise specified) that the universe is fully ionized, i.e. the free electron number density $n_e = n_\mathrm{H} + 2 n_\mathrm{He}$, where $n_\mathrm{H}$ and $n_\mathrm{He}$ refer to the number densities of the relevant atomic nuclei.

To solve for the electron's energy, we will assume that redshifting, heating, and ICS can be treated as continuous loss processes in the energy range of interest, which is $E_e \lesssim 10^{11}$~eV.
Then, the energy loss rate is given by
\begin{equation}
    \frac{d E_e}{dt} = - H E_e \frac{E_e + 2m_e}{E+m_e} - \frac43 \sigma_T \gamma^2 \beta^2 \rho_\mathrm{CMB} - \frac{4\pi e^4 n_e \ln \Lambda}{m_e \beta},
    \label{eqn:loss_rate}
\end{equation}
where $H$ denotes the Hubble parameter, $\sigma_T$ is the Thomson cross-section, $\beta$ is the electron velocity and $\gamma = 1/\sqrt{1-\beta^2}$ the Lorentz factor, $\rho_\mathrm{CMB}$ is the energy density of the CMB, $e$ is the electron charge, $\ln \Lambda$ is the Coulomb scattering logarithm, and $m_e$ is the electron mass.
By integrating Eq.~\eqref{eqn:loss_rate} over several values of $E_{e,0}$ and $1+z_0$ and tabulating the results, we obtain precomputed tables of the electron energy transfer function that can then be used for the post-reionization cooling cascade.

Fig.~\ref{fig:Ee_transfer} shows the resulting transfer function, with the left panel showing how electrons lose their energy when injected at $1+z_0 = 4$, and the right panel showing how much energy the electrons have today when injected at different times.
The left panel shows that high energy electrons can still lose energy very quickly at these low redshifts: for an electron that initially had energy $E_{e,0} = 10^{12}$~eV, the electron energy transfer function drops by orders of magnitude even for small redshift steps that are sufficient to resolve subsequent cooling at lower energies.
As a result, in order to accurately capture how high energy electrons lose their energy, the transfer function must be very finely binned in $1+z$.
Since this fine binning is not necessary for lower energy electrons, we provide functions to compute the transfer function using only one redshift grid for all electrons, \texttt{generate\_lowz\_electron\_tf()}, or to use separate grids for high-energy and low-energy electrons, \texttt{generate\_lowz\_electron\_tf\_tworegime()}, with the default threshold between the two regimes set to be $E_e = 10^8$~eV.

\begin{figure}
    \centering
    \includegraphics[width=\linewidth]{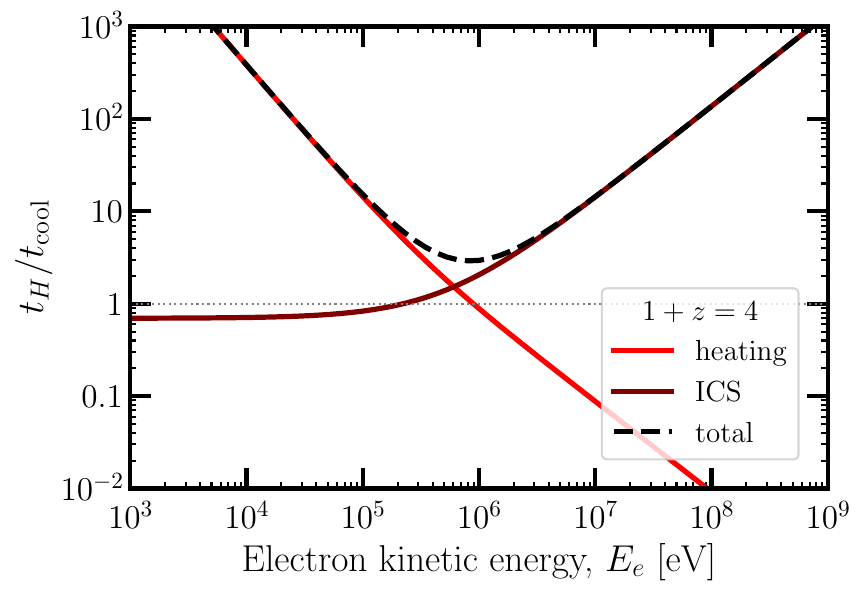}
    \caption{
        A comparison of electron cooling timescales to the Hubble time at $1+z = 4$. 
        Ratios much greater than unity indicate that the cooling process is very efficient.
        The total cooling timescale becomes comparable to Hubble at electron kinetic energies around an MeV; above this, electrons cool very efficiently through ICS and below this, electrons cool very efficiently by depositing their energy in the form of heat.
    }
    \label{fig:elec_timescales}
\end{figure}
\begin{figure}
    \centering
    \includegraphics[width=\linewidth]{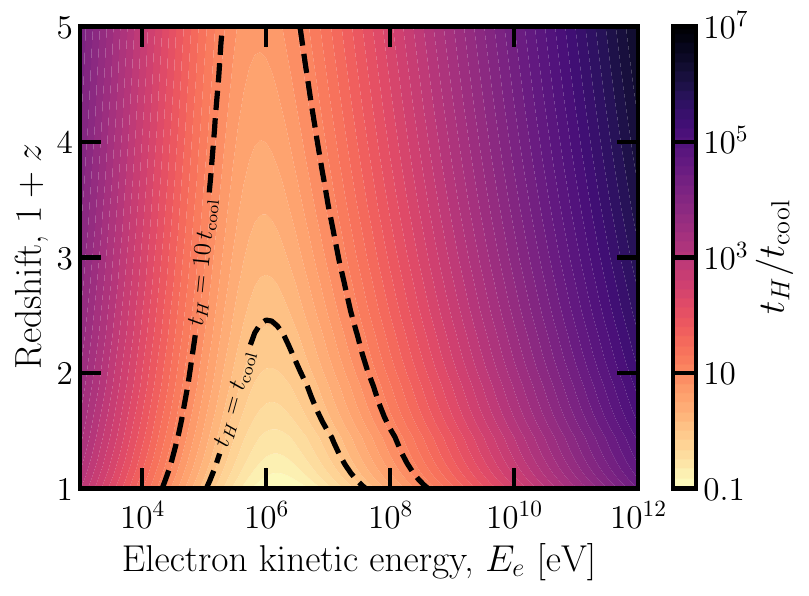}
    \caption{
        Contours of the electron cooling time (over all relevant processes in a fully ionized universe) relative to Hubble across both electron energy and redshift.
        Black dashed lines indicate where $t_H / t_\mathrm{cool} = 1$ and $t_H / t_\mathrm{cool} = 10$.
        The smallest values of $t_H / t_\mathrm{cool}$ lie near electron energies at MeV scales and can be well below unity, showing where electrons are no longer fast-cooling.
    }
    \label{fig:elec_contours}
\end{figure}
In Fig.~\ref{fig:elec_timescales}, we plot the cooling timescales for an electron ($t_\mathrm{cool} = - 1 / (d \ln E / dt)$) via heating or ICS at $1+z=4$, relative to a Hubble time, which we denote $t_H = 1 / H(z)$~\cite{2010MNRAS.404.1869F}.
We see that the total cooling rate is slowest for electron energies of $E_e \sim 10^6$~eV; above this, electrons cool very quickly by ICS and below this, electrons cool very quickly by depositing their energy into heat.
We show how $t_H / t_\mathrm{cool}$ (where $t_\mathrm{cool}$ includes both ICS and heating) varies across both redshift and energy in Fig.~\ref{fig:elec_contours}.
We see that across all redshifts, cooling is always slowest around $E_e \sim 10^6$~eV.
Moreover, at $1+z < 2.5$, this ratio can drop below unity, indicating that the electrons are cooling very inefficiently.
This justifies the development of the methods described below for calculating energy deposition by electrons without assuming they lose their energy quickly within a redshift step.

\subsection{Inverse Compton Scattering}
\label{sec:ICS}

For most electrons, we calculate the spectrum of secondary photons resulting from ICS using the built-in functionality of \DH, which is described in Appendix A of Ref.~\cite{Liu:2019bbm}.
At the highest energies we consider, we must use very fine redshift steps to accurately evolve the electron's energy loss, as was already discussed in Section~\ref{sec:Ee_transfer}.
Calling the full ICS expressions from \DH at every redshift step can be relatively slow and would bottleneck the speed of the post-reionization calculation.

Therefore, for electrons with energy $E_e > 10^8$~eV, we instead use a faster approximation that is accurate up to $E_e \sim 10^{11}$~eV and takes advantage of scaling relations within the high-energy expression.
The expression for the spectrum of photons scattering off of an electron with Lorentz factor $\gamma$ is given in the Thomson limit by~\cite{Blumenthal:1970gc}
\begin{align}
    \frac{dN_\mathrm{ph}}{dt dE_\mathrm{ph}} &= 2 \pi \frac{\alpha^2}{m_e^2 \gamma^2} \int dE \, \frac{1}{E} \frac{dN_\mathrm{CMB}}{dV dE} f \left( \frac{E_\mathrm{ph}}{4 E \gamma^2} \right), \n
    f(x) &= 2x \ln x + x + 1 - 2 x^2,
    \label{eq:ICS_secondary_photons}
\end{align}
where $\alpha$ is the fine structure constant.

Recalculating this integral for every electron energy at every redshift step would be very costly.
Instead, following Appendix A of Ref.~\cite{Liu:2019bbm}, we can save on time recalculating this expression by using the scaling relation
\begin{equation}
    \frac{dN_\mathrm{ph}}{dt dE_\mathrm{ph}} (\gamma, \zeta T, E_\mathrm{ph}) = \zeta^4 \frac{dN_\mathrm{ph}}{dt dE_\mathrm{ph}} (\zeta \gamma, T, \zeta E_\mathrm{ph}) .
\end{equation}
In this regime, we can also take advantage of the second scaling relation
\begin{equation}
    \frac{dN_\mathrm{ph}}{dt dE_\mathrm{ph}} (\xi \gamma, T, E_\mathrm{ph}) = \frac{1}{\xi^2} \frac{dN_\mathrm{ph}}{dt dE_\mathrm{ph}} (\gamma, T, E_\mathrm{ph}/\xi^2) .
\end{equation}
Hence, to obtain the secondary photons from inverse Compton scattering, we pre-calculate the Compton spectrum at $\gamma_\mathrm{fid} = 10^3$ and $1+z_\mathrm{fid} = 4$ and use the above scaling relations to quickly compute the spectrum at other energies and redshifts.

\subsection{Heating and $y$-type spectral distortions}

For a single electron, the rate at which it loses energy due to Coulomb heating is given by~\cite{2010MNRAS.404.1869F}
\begin{equation}
    \dot{q} (E_e, z) = 4 \pi \alpha^2 \frac{n_e (z) \ln \Lambda}{m_e \beta},
    \label{eq:electron_heating}
\end{equation}
where for the Coulomb logarithm, we use~\cite{2010MNRAS.404.1869F}
\begin{equation}
    \ln \Lambda = \ln \left[ 4E \left( \frac{4 \pi \alpha n_e(z)}{m_e} \right)^{-1/2} \right] .
\end{equation}
In this expression, $n_e (z)$ is the number density of background electrons---the rate of change in the global matter temperature due to exotic heating is then
\begin{equation}
    \frac{dT}{dt} = \frac{2 \dot{q} N_{e, nt}}{3 (1+\chi+x_e) n_\mathrm{H}} ,
    \label{eq:dTdt}
\end{equation}
where $N_{e,nt}$ is the number of non-thermal electrons per volume at any given time, $\chi \equiv n_\mathrm{He} / n_\mathrm{H}$ is the ratio of helium to hydrogen nuclei, and $x_e \equiv n_e / n_\mathrm{H}$ is the free electron fraction.
To connect with the machinery of \DH, we can also parameterize this heating rate in terms of $f_\mathrm{heat}$, which is defined through
\begin{equation}
    \frac{3 (1+\chi+x_e) n_\mathrm{H}}{2} \frac{dT}{dt}
    = f_\mathrm{heat} (z) \left( \frac{dE}{dV dt} \right)^\mathrm{inj} .
\end{equation}
In other words, $f_\mathrm{heat}$ is the amount of energy deposited into heat on a redshift step relative to the amount of energy injected at that step, where the depositions may have originated from injections either at that step or previous steps.

For the full code pipeline described in \citetalias{paperII}, thermal-type spectral distortions are calculated using the change in temperature as determined by integrating the full rate equation using $f_\mathrm{heat}$.
For the purposes of the cross-checks presented in the remainder of this paper, we present an estimate of the $y$-type spectral distortion contributed from these low redshifts. 
Integrating the term in Eq.~\eqref{eq:dTdt} gives an estimate of the change in temperature relative to $\Lambda$CDM, $\Delta T$, which we can convert into a $y$-parameter characterizing the amplitude of the exotic spectral distortion,
\begin{equation}
    y = \int dt \frac{\Delta T}{m_e} \sigma_T n_e .
\end{equation}
Note that this expression neglects the interaction between this and other terms contributing to the matter temperature evolution, but it is sufficient for an estimate.

Then the shape of the $y$-type distortion, in terms of the specific intensity, is given by~\cite{Chluba:2018cww,Liu:2023fgu}
\begin{equation}
    \Delta I_\nu = y \times 4\pi \nu^3 \frac{x e^x}{(e^x - 1)^2} \left[ x \coth \left( \frac{x}{2} \right) - 4 \right] ,
\end{equation}
where $\nu$ is the photon frequency and $x \equiv 2\pi\nu / T_\mathrm{CMB}$, with $T_\mathrm{CMB}$ being the CMB temperature.

\begin{widetext}
\section{Full pipeline}
\label{sec:pipeline}

Having described the necessary ingredients in previous sections, we now outline the full pipeline for calculating energy deposition of particles at low redshifts after reionization.
The primary function for evolving particle energies is \texttt{evolve\_at\_lowz()}.
The most important arguments of this function are
\begin{itemize}
    \item \texttt{DM\_process}: the process by which dark matter injects energy. 
    Currently, the only options are \texttt{`decay'} or \texttt{`swave'} annihilation.

    \item \texttt{primary}: the types of particles resulting from the injection.
    Currently, the only options are $e^+ e^-$ pairs, specified with the option \texttt{`elec'}, or photon pairs, specified with the option \texttt{`phot'}. 
    
    \item \texttt{mDM}: the mass of the dark matter particle, $m_\mathrm{DM}$. 
    
    \item \texttt{lifetime}: the dark matter lifetime $\tau$ if \texttt{DM\_process = `decay'}.
    
    \item \texttt{sigmav}: the thermally averaged annihilation cross-section $\langle \sigma v \rangle$ if \texttt{DM\_process = `swave'}.
    
    \item \texttt{initial\_spec\_phot}: the initial spectral distortion. This option is useful, for example, for taking the spectral distortion output by \DH at $1+z = 4$ and then continuing to process its evolution at later redshifts.
\end{itemize}
One can also specify the starting and ending redshifts ($z_s$ and $z_e$, respectively) for the calculation using the variable names \texttt{start\_rs} and \texttt{end\_rs}, which are by default set to 4 and 1, respectively, as well as the log redshift step \texttt{dlnz}, which is by default set to 0.008 to match what is often used in \DH.

Similar to what is done in \DH, we assume that when energetic particles cool, they only ever scatter against background particles (as opposed to other nonthermal particles).
Moreover, since the universe is fully ionized at the redshifts that we are considering and the relevant cooling processes do not depend on the gas temperature, the cooling cascade of one set of injected particles does not affect the cooling cascade of another set.
Then we can design the procedure for evolving the cooling cascade as follows: 
\begin{enumerate}
    \item At a given injection redshift $z_\mathrm{inj}$, compute the number of primary photon or electron-positron pairs produced per baryon during that step.
    The injection rate is given for different processes by
    \begin{equation}
        \frac{dN_\mathrm{pri}}{dV dt} (1+z_\mathrm{inj}) = 
        \begin{cases}
            \frac{\rho_\mathrm{DM,0}^2 (1+z_\mathrm{inj})^6}{m_\mathrm{DM}^2} \langle \sigma v \rangle, & \mbox{(annihilations),} \\
            \frac{2 \rho_\mathrm{DM,0} (1+z_\mathrm{inj})^3}{m_\mathrm{DM} \tau}, & \mbox{(decays),}
        \end{cases}
    \end{equation}
    where $\rho_\mathrm{DM,0}$ is the present-day dark matter density.
    Note that although we write the injection rate in terms of the mean density here, \DH includes the option to include a boost factor due to the formation of halos and halo substructure~\cite{Liu:2016cnk,Liu:2019bbm}.
    
    In addition, although the injected particles here may include positrons, we treat positrons as equivalent to electrons and neglect their annihilation.
    The annihilation would result in photons with energies of $E_\gamma \sim m_e$, which fall well into the transparency window at these redshifts~\cite{Slatyer:2009yq}.
    We therefore leave an implementation of this contribution to future work;  this choice may underestimate the low-redshift contribution spectral distortion  especially for scenarios where the positrons are produced non-relativistically, but we expect this underestimation to be significant only when the contribution is already quite small.

    \item If the primaries are electrons, use the electron energy transfer function to determine the kinetic energy $E_e(z_\mathrm{inj} \to z)$ that each electron would have at \textit{every} later redshift $z$, accounting for adiabatic losses, ICS, and heating as it cools.
    Add this population to the electron spectrum at each future redshift and integrate the electron heating rate in Eq.~\eqref{eq:electron_heating} over $z$ to obtain the primary electron heating term. If the primaries are photons instead, add them directly to the photon spectrum at $z_\mathrm{inj}$.

    \item Loop over the subsequent redshifts $z' < z_\mathrm{inj}$, tracking the photon and electron spectra produced by this injection's cascade so far. At each step:
    
    \begin{enumerate}
        \item Redshift the accumulated photon spectrum from the previous step to $z'$.
        
        \item Using the electron spectrum assigned to $z'$, calculate the spectrum of secondary photons produced via ICS off the CMB using Eq.~\eqref{eq:ICS_secondary_photons}, and also subtract from it the CMB photons that were upscattered in the process. 
        Very energetic electrons ($E_e > 10^8$~eV) are evolved on a finer redshift grid within this step, in order to accurately capture their rapid cooling.
        
        \item Compute the photons that pair-produce off nuclei and off free electrons, remove them from the photon spectrum, and calculate the resulting spectrum of secondary electrons.
        The cross-sections for pair production are taken from Ref.~\cite{Slatyer:2009yq}.
        This contributes to the total spectrum of secondaries, $dN_{e,\mathrm{sec}}/dz'dE_e$, which is normalized here to be per primary particle.
        
        \item Using precomputed Compton scattering rate tables, scatter the remaining photon spectrum off free electrons, obtaining both the redistributed photon spectrum and an additional contribution to $dN_{e,\mathrm{sec}}/dz'dE_e$.
        For details about how to calculate the secondary electrons from Compton scattering, see Refs.~\cite{Slatyer:2009yq,Slatyer:2015jla,Slatyer:2015kla}.
        
        \item For each of the secondary electron populations produced in this step (from pair production and from Compton scattering), repeat step 2: use the transfer function to find their kinetic energy $E_e(z' \to z)$ at every later redshift $z$, add them to the future electron spectra, and integrate $\dot q_e$ over $z$ to obtain their contribution to the heating rate.
    \end{enumerate}

    \item When $z'$ reaches the end of the evolution, add the resulting photon spectrum to the total spectral distortion accumulated over all injection steps.

    \item Once the loop over all injections is complete, take the total per-baryon heating rate accumulated at each redshift step (summed over the contributions of every injection) and use it to output $f_\mathrm{heat}$ and solve for the resulting temperature perturbation $\Delta T(z)$, with boundary condition $\Delta T(z_s) = 0$. Integrate $\Delta T(z)$, weighted by the free electron density and the Compton scattering rate, over the full redshift range to obtain the Compton $y$-parameter, and add the corresponding $y$-type spectral distortion to the total photon spectrum.
\end{enumerate}
By then looping over all injection redshift steps, we compute the entire cooling cascade.
In the case of the $y$-parameter for exotic contributions, this procedure effectively amounts to discretizing the equation
\begin{align}
    y &= \frac{2 \sigma_T n_B}{3 m_e (2+3\chi) n_\mathrm{H}}
    \int_{z_{s}}^{z_{e}} \frac{n_e}{H(z'') (1+z'')} dz''
    \int_{z_{s}}^{z''} \frac{dz}{H(z) (1+z)} \dot{Q} (z) \n
    \dot{Q} (z) &= \int_{z}^{z_{s}} \frac{dz_\mathrm{inj}}{H(z_\mathrm{inj}) (1+ z_\mathrm{inj})} 
    \frac{1}{n_B (z_\mathrm{inj})} \n
    &\qquad\qquad \times \Bigg[ \underbrace{ \frac{dN_{e,\mathrm{pri}}}{dV dt} (z_\mathrm{inj}) \dot q \big(E_e(z_\mathrm{inj} \to z),z\big)}_{\text{primary electron heating}} 
    + \underbrace{\int_{z}^{z_\mathrm{inj}} dz'\int_0^\infty dE_e \frac{dN_{e,\mathrm{sec}}}{dz' dE_e}(z'|z_\mathrm{inj}) \dot q \big(E_e(z' \to z),z\big)}_{\text{secondary (Compton scattering + pair production) electrons}}
    \Bigg] ,
\end{align}
where $\dot{Q}$ represents the energy into heating per time per baryon and $n_B$ is the number density of baryons.

\end{widetext}

\subsection{Validation against \DH}
\label{sec:validation}

\begin{figure*}
    \centering
    \includegraphics[width=0.45\linewidth]{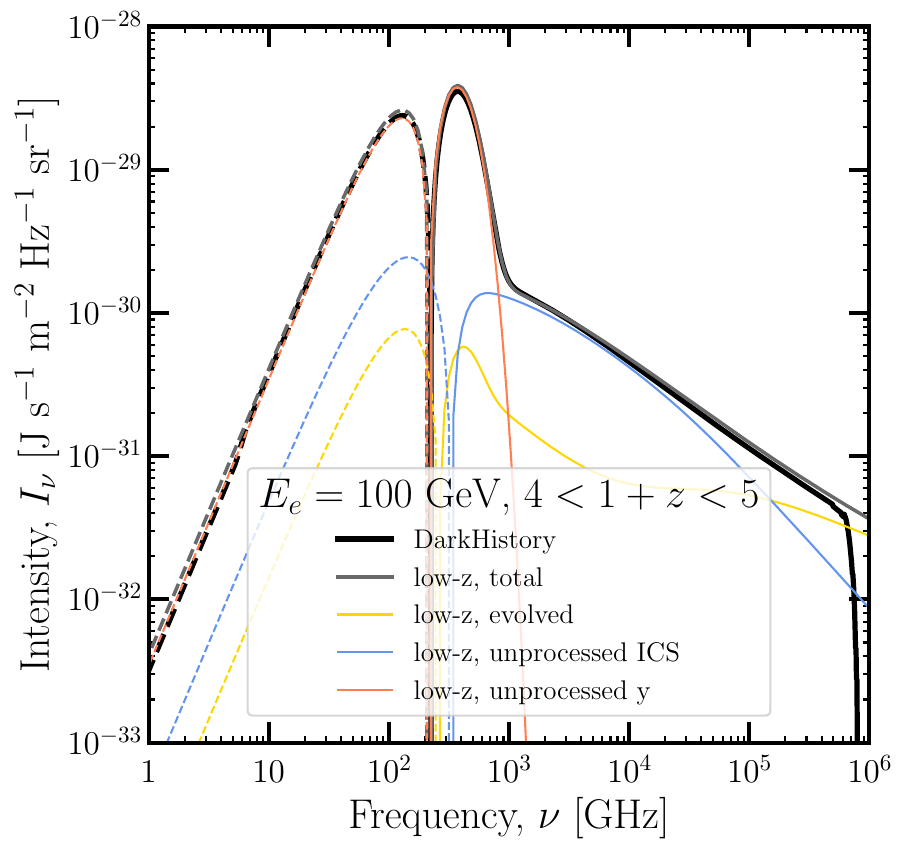}
    \includegraphics[width=0.45\linewidth]{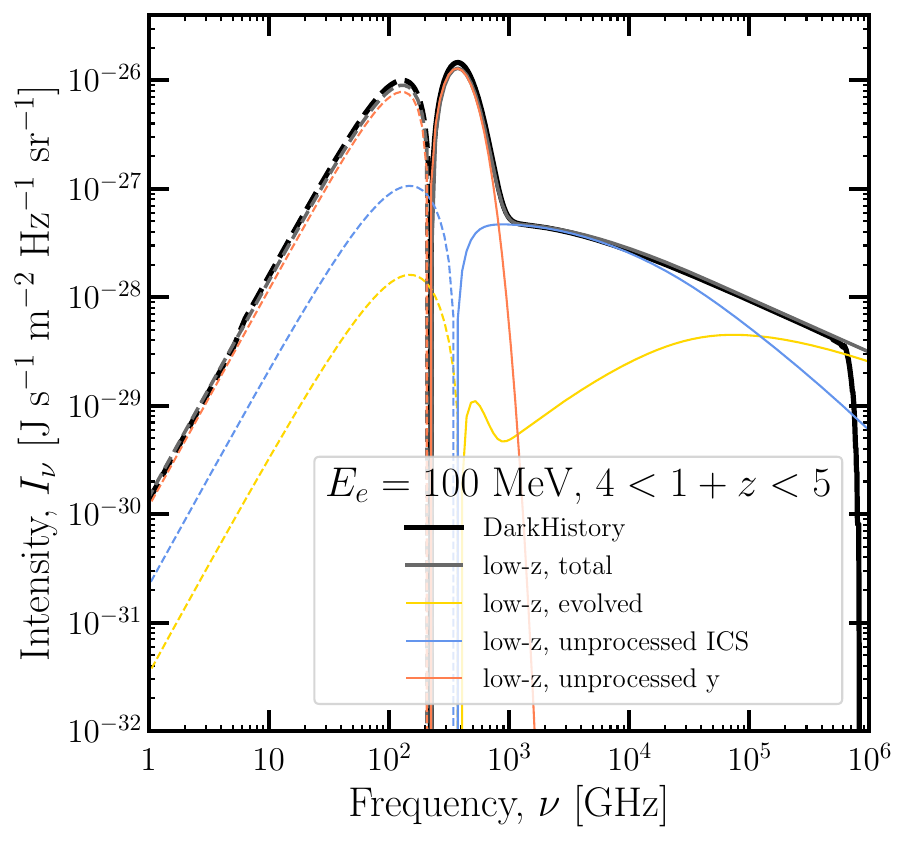}
    \caption{
        Spectral distortions calculated from \DH and the new post-reionization method for models of dark matter decaying to $e^+ e^-$ pairs at $4 < 1+z < 5$.
        Dashed lines indicate negative values of the spectral distortion.
        The \DH output is shown as the thick black line and assumes that all electrons have thermalized by $1+z = 4$.
        The post-reionization output is shown as the yellow line---the resulting signal is much smaller compared to \DH because some electrons are still propagating at $1+z = 4$ and have not deposited their energy into spectral distortions.
        If these remaining electrons are processed through \DH's energy deposition module, the resulting contributions from ICS and heat are shown in blue and red, respectively.
        The sum of the post-reionization and ``unprocessed" contributions is shown in grey and matches the \DH output closely, verifying that the new method correctly tracks the evolving spectrum of electrons.
    }
    \label{fig:compare_z4-5}
\end{figure*}
\begin{figure*}
    \centering
    \includegraphics[width=0.45\linewidth]{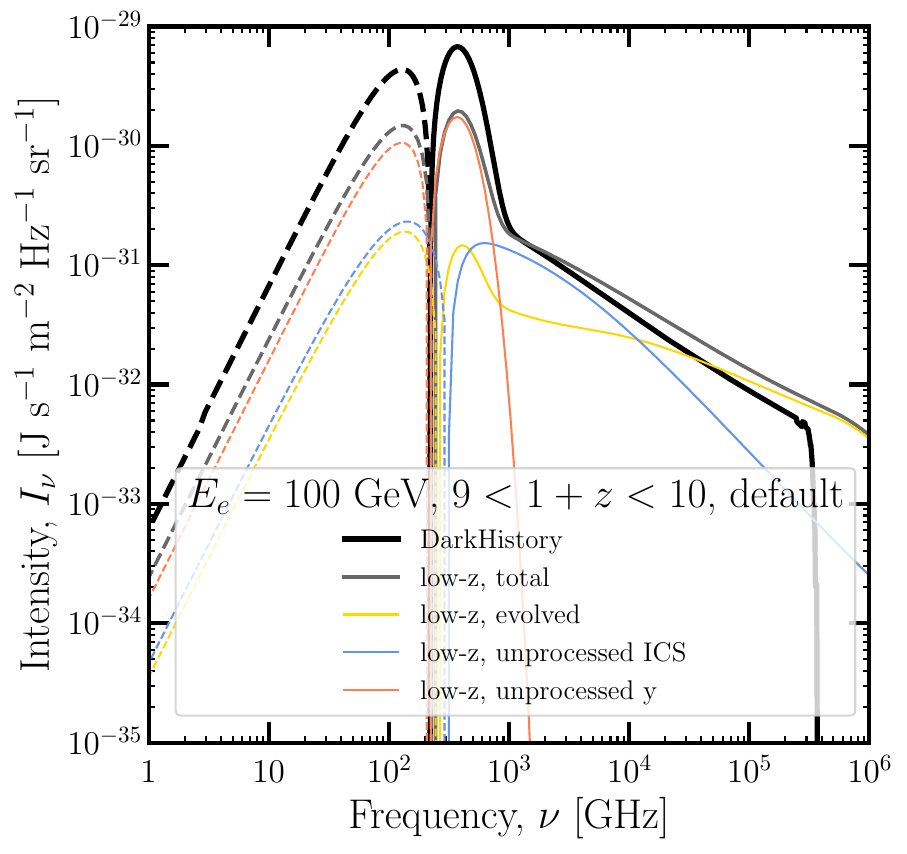}
    \includegraphics[width=0.45\linewidth]{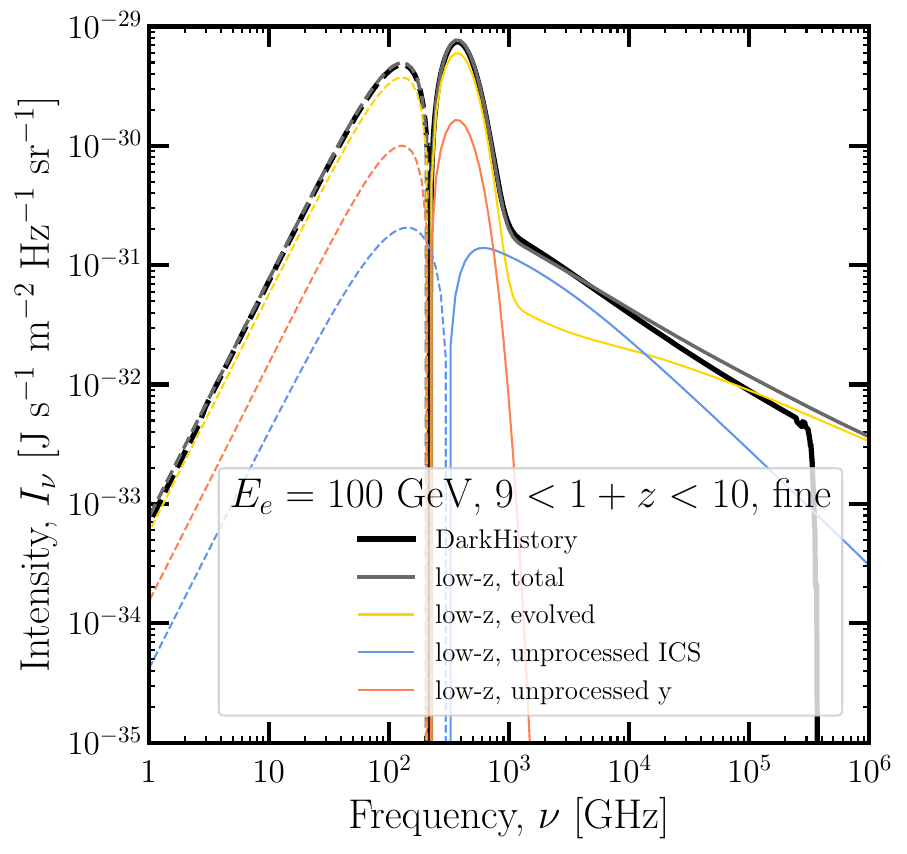}
    \caption{
        Similar to Fig.~\ref{fig:compare_z4-5} but at $9 < 1+z < 10$.
        Left shows the result of the comparison when using the default redshift grid (with an effective redshift step of $d \ln (1+z) = -3.7 \times 10^{-5}$) for the low redshift electron energy transfer functions---the redshift steps are too coarse to accurately capture energy deposition at these higher redshifts.
        By making the redshift grid finer with a step size of $d \ln (1+z) = -2.2 \times 10^{-6}$, we can restore the agreement between \DH and the post-reionization/unprocessed contributions.
    }
    \label{fig:compare_z9-10}
\end{figure*}
As explained in Refs.~\cite{Liu:2019bbm,Liu:2023fgu}, when electrons cool very quickly within a timestep, one can determine how much energy the electrons have lost to different channels after cooling completely by solving a triangular system of equations---as a result, there is no need within \DH to track electrons at any intermediate time between when they are produced and when they are thermalized.

As was shown in Section~\ref{sec:Ee_transfer}, at the low redshifts under consideration, electrons with $E_e \gtrsim 10^8$~eV lose energy quickly within a redshift step.
However, the resulting intermediate energy electron and the secondary electrons produced in the cascade may not cool quickly.
Hence, we do \textit{not} necessarily expect the outputs of \DH and the post-reionization calculation to match when comparing at a particular redshift---at the final redshift, \DH will have assumed that all remaining electrons have thermalized and deposited their energy, whereas in reality, electrons may still be propagating with non-negligible kinetic energies.

Since the post-reionization method \textit{does} track intermediate spectra of electrons, what one can do is evolve the electrons over a narrow redshift range (so that energy losses to redshifting are not significant), and then process the remaining spectrum of electrons with \DH's own electron deposition treatment to imitate instantaneous thermalization.
The resulting spectral distortion should then closely match the output of \DH over the same redshift range.
Such a comparison serves to validate that our post-reionization method is tracking the intermediate spectra of electrons correctly and we test it for a few different electron energies and redshift ranges.

Figure~\ref{fig:compare_z4-5} compares the spectral distortions between \DH and the post-reionization calculation at $4 < 1+z < 5$.
The models shown are for dark matter decaying with a lifetime of $10^{26}$~s to $e^+ e^-$ pairs, where the daughter particles carry energy of $100$~GeV (left panel) or $100$~MeV (right panel).
The black curves show the spectral distortion calculated by \DH.
When running the post-reionization calculation the spectral distortion output at $1+z = 4$ is shown in yellow---the signal is significantly smaller than the \DH result because there is still considerable energy contained in electrons propagating at $1+z = 4$.
If we process the remaining electrons through \DH's electron energy deposition module, the resulting spectral distortion contributions from ICS and heating are shown in blue and red, respectively.
The sum of the post-reionization distortion and these ``unprocessed" contributions is shown in grey and matches the \DH result nearly perfectly for both the $E_e = 100$~GeV and $E_e = 100$~MeV cases.

As a second check, we also verify that the post-reionization method can be pushed to higher redshifts and still match the \DH output, so long as the universe is artificially held to be fully ionized within \DH.
One issue is that high energy electrons cool even faster at higher redshifts due to the increased background density.
As a result, the default binning for fast-cooling electrons, which has an effective redshift step of $d \ln (1+z) = -3.7 \times 10^{-5}$, is insufficient to accurately track their energy deposition.
This is shown in the left panel of Fig.~\ref{fig:compare_z9-10}---the post-reionization signal summed with the unprocessed ICS and heating contributions is a factor of a few away from the \DH result.

If we decrease the redshift step to $d \ln (1+z) = -2.2 \times 10^{-6}$, this is sufficient to restore agreement between the two methods, as shown in the right panel of Fig.~\ref{fig:compare_z9-10}.
This is approximately the finest binning to which the post-reionization method can be pushed on a conventional laptop---using this redshift step out to $1+z = 10$ generates transfer function tables that contain approximately $12$ gigabytes of data.
For tracking the evolution of energy deposition at higher redshifts or for more energetic particles, the quick thermalization assumption of \DH is valid and leads to a computationally less-expensive calculation.

\section{Examples}
\label{sec:examples}
\begin{figure*}
    \centering
    \includegraphics[width=0.9\linewidth]{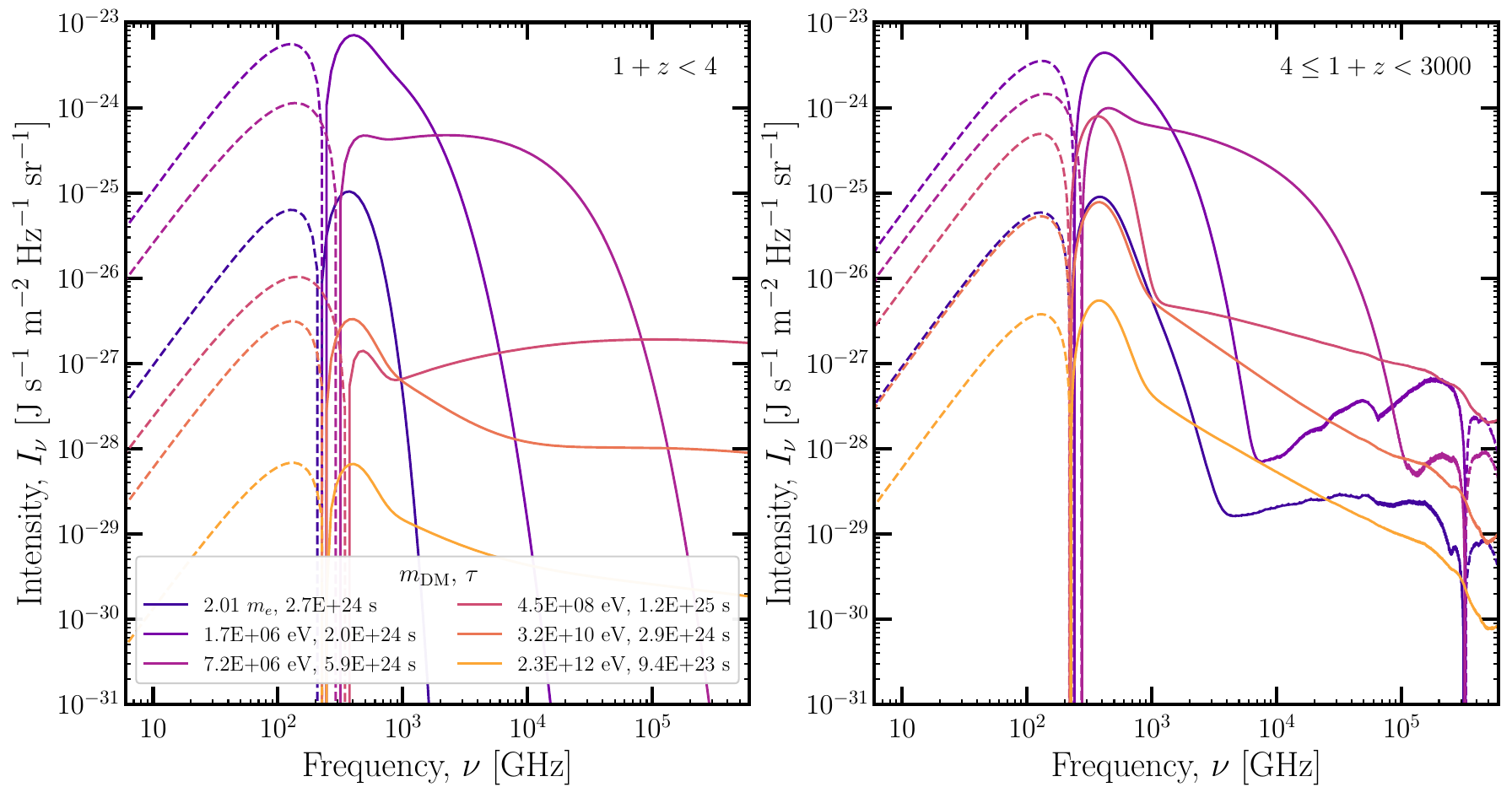}
    \caption{
        Spectral distortions from dark matter decaying to $e^+ e^-$ pairs, contributed from different redshift ranges. 
        Dashed lines indicate negative values of the spectral distortion.
        The masses and lifetimes were chosen to be at the CMB power spectrum limits from Ref.~\cite{Slatyer:2016qyl}.
        \textit{(Left)} The contributions from $1+z < 4$, as calculated using the new pipeline described in this work.
        \textit{(Right)} The contributions from $4 < 1+z < 3000$, as calculated using \DH.
        For models $m_\mathrm{DM} < 7.2 $~MeV, the spectral distortions from both redshifts ranges are comparable.
        At higher masses, the post-reionization contributions become subdominant to the contributions from $4 < 1+z < 3000$.
    }
    \label{fig:compare_ranges}
\end{figure*}
Having validated the post-reionization calculation described in this work, we are set up to accurately compare the spectral distortions contributed by the original \DH redshift range, $4 < 1+z < 3000$, and by the missing low-redshift range $1+z < 4$.
Fig.~\ref{fig:compare_ranges} shows the spectral distortions contributed from both redshift ranges for a few different models of dark matter decaying to $e^+ e^-$ pairs.
For each dark matter mass, the lifetime was chosen to be at the lower limit from CMB power spectrum constraints~\cite{Slatyer:2016qyl}.

One major qualitative difference between the two redshift ranges is the contributions from atomic lines.
Between $4 < 1+z < 20$, as the universe is reionized, transitions between the different energy states of hydrogen result in the emission of atomic lines, which appear as the bumpy features above frequencies of $\sim 10^4$~GHz.
Note that this version of \DH employs a finer photon energy binning than what was used in Ref.~\cite{Liu:2023nct}, which results in sharper features.

Comparing the amplitude of the spectral distortions from both redshift ranges, we find that for models with $m_\mathrm{DM} < 7.2 $~MeV, the spectral distortions are comparable.
At higher masses, the post-reionization contributions become generally subdominant to the contributions from $4 < 1+z < 3000$.
This highlights the necessity of including a proper calculation of the low redshift contributions.

\begin{figure}
    \centering
    \includegraphics[width=0.9\linewidth]{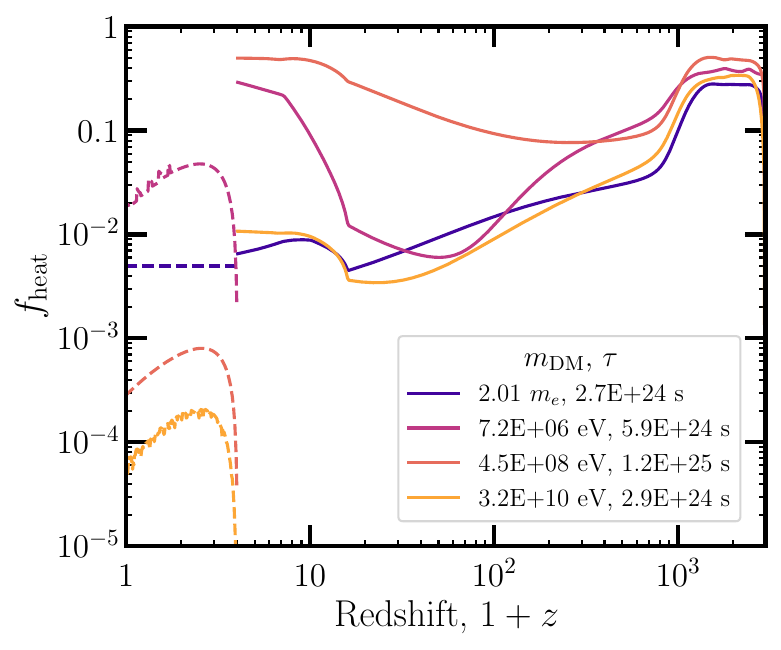}
    \caption{
        The amount of energy deposited into heat in terms of $f_\mathrm{heat}$ for some of the same models as shown in Fig.~\ref{fig:compare_z4-5}.
        Solid lines show the output of the \DH calculation, while dashed is the result of the post-reionization method presented in this work.
    }
    \label{fig:compare_fheat}
\end{figure}

In Fig.~\ref{fig:compare_fheat}, we show the output for $f_\mathrm{heat}$ from some of the same models as in Fig.~\ref{fig:compare_z4-5}.
Solid lines show the output from \DH, e.g. for $1+z > 4$, and dashed lines show the output from this post-reionization method at $1+z \leq 4$.
The two calculations nearly match at $1+z = 4$ for the lowest mass model at $m_\mathrm{DM} = 2.01 m_e$.
This is because after reionization, the $e^+e^-$ resulting from the decay rapidly lose their kinetic energy into heat and then annihilate into photons with energy $E_\gamma = m_e$, which, to a first approximation, simply redshift since they have no efficient cooling process.
The amount of energy deposited into heat is therefore
\begin{equation}
    f_\mathrm{heat} \approx \frac{m_\mathrm{DM} - 2 m_e}{m_\mathrm{DM}} 
    \approx  0.005.
\end{equation}
The \DH result at $1+z = 4$ can be slightly larger than this value, since there may be additional heating due to secondary particles that propagated from higher redshifts or photoionizations off of a residual amount of neutral hydrogen.

The large discontinuity in $f_\mathrm{heat}$ at $1+z = 4$ for injections of higher energy $e^+ e^-$ pairs can be understood as follows.
Consider an electron injected with an initial energy $E_\mathrm{init} \gtrsim 10^8$~eV, corresponding to a Lorentz factor of $\gamma \gtrsim 200$.
This electron will quickly lose energy through ICS, producing photons with energy $E_\gamma \sim \gamma^2 T_\mathrm{CMB} (z)$.
If the universe is completely ionized so that photoionization is not an available process, then the secondary photons have no channel by which they can efficiently produce secondary electrons.
Hence, the main contributions to heating come from the initial electrons cooling to the point where heating is the dominant energy-loss process, which occurs at approximately $E\sim$ MeV from Fig.~\ref{fig:elec_timescales}.
Then the fraction of energy deposited into heat in the absence of photoionizations can be roughly estimated as $\sim 10^6 \,\mathrm{eV}/E_\mathrm{init}$.
For electrons with energy above $E \sim$~GeV, the secondary photons from ICS are numerous and energetic enough that heating contribution from subsequently Compton scattered electrons can dominate over the primary electrons, raising this final fraction.

On the other hand, if there is some neutral hydrogen available, then photons will efficiently photoionize these atoms when their energy is $13.6\,\mathrm{eV} \leq E_\gamma \lesssim 1\,\mathrm{keV}$.
They will produce secondary electrons at a similar energy, which quickly deposit their energy into heat.
To upscatter CMB photons into this energy range, the CMB must be scattering off of electrons with $\gamma \lesssim 10^3$ or $E_e \lesssim 5 \times 10^8$~eV.
Then the fraction of energy lost into heat can be roughly estimated as $\sim 5 \times 10^8 \,\mathrm{eV}/E_\mathrm{init}$.
Compared to the case where there are no photoionizations, the amount of heating in this case is greater by a factor of about 500 for $m_\mathrm{DM} = 4.5 \times 10^8$~eV. The difference is smaller at $m_\mathrm{DM} = 3.2 \times 10^{10}$~eV due to the rising Compton scattering contribution.

While this provides a qualitative description of the large discontinuity at $1+z=4$ shown in Fig.~\ref{fig:compare_fheat}, we caution that the full story is somewhat more complicated, as photons injected at redshifts above $1+z=4$ are tracked within \DH and propagated to the low-redshift code, and so there can also be contributions to heating at a specified time from the cooling of these photons (not simply from recently-injected electrons). We defer a complete discussion of these effects to \citetalias{paperII}, where we examine the space of signals from energy injections localized in redshift.

\begin{figure}
    \centering
    \includegraphics[width=0.9\linewidth]{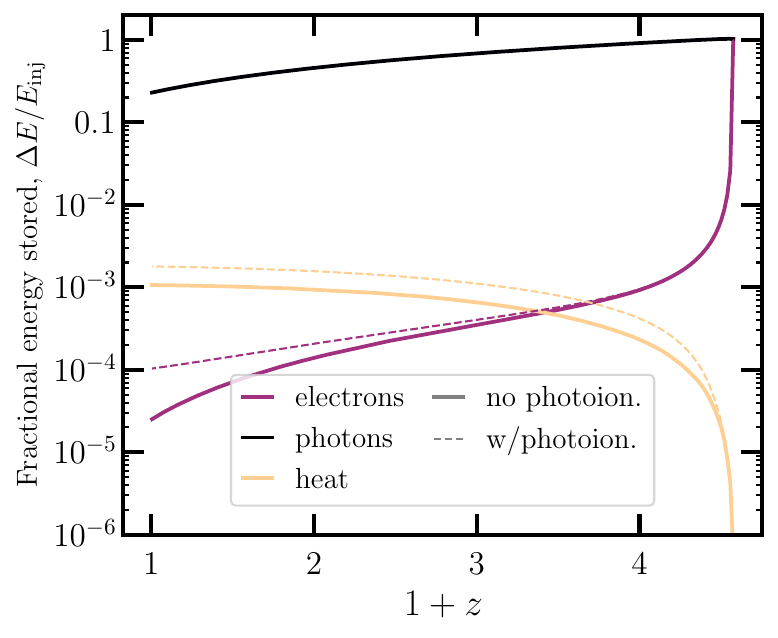}
    \caption{
        For an injection of electrons with $E_e = 10^{10}$~eV at $1+z_\mathrm{inj} = 4.7$, the fraction of the injected energy in the form of photons, electrons, or heat at subsequent redshifts.
    }
    \label{fig:photoion}
\end{figure}
To demonstrate the dramatic effect that even a small amount of neutral hydrogen can have, we show in Fig.~\ref{fig:photoion} the effect of injection of electrons with $E_e = 10^{10}$~eV at a single redshift ($1+z = 4.7$) and fraction of energy stored in the form of electrons, photons, and deposited heat at subsequent redshifts.
The solid lines show the effect of no photoionizations, i.e.~$x_\mathrm{HI} = 0$, which is the default assumption of this new code pipeline.
The dashed lines show the effect of a small amount of neutral hydrogen, $x_\mathrm{HI} = 4.5 \times 10^{-5}$---this value is chosen because within the \DH transfer function tables for energy deposition by high energy photons, this is the smallest value of $x_\mathrm{HI}$ available.
Even with such a small amount of residual neutral hydrogen, the amount of energy contained in electrons increases by a factor of a few and the amount of energy in heating doubles at $z = 0$.
We note that the post-reionization calculation developed here does not yet self-consistently track $x_\mathrm{HI}$---in other words, $x_\mathrm{HI}$ is held fixed at $4.5 \times 10^{-5}$ for the sake of this cross-check, instead of evolving due to the effect of photoionizations.
We defer a more flexible treatment of $x_\mathrm{HI}$ to future work.

\section{Conclusion}
\label{sec:conclusion}

We have presented a new pipeline, built on top of \DH, for calculating the CMB spectral distortions sourced by exotic energy injection at low redshifts, $1+z < 4$, a regime that had been neglected by all previous works to our knowledge.
Unlike the redshift range $4 < 1+z < 3000$ treated by the existing \DH code, electron cooling at these late times is no longer guaranteed to be fast compared to the Hubble rate, so the assumption of instantaneous thermalization used at higher redshifts breaks down.
We addressed this by explicitly propagating the spectra of both electrons and photons across redshift steps, treating redshifting, Compton and inverse Compton scattering, and Coulomb heating as continuous energy-loss processes, while also including the effect of pair production off of gas, and precomputing electron energy transfer functions and scaling relations for the ICS spectrum to keep the calculation computationally tractable.

We validated the new post-reionization method against \DH's existing treatment by evolving electrons over overlapping redshift ranges at energies where the two treatments should agree and comparing the resulting spectral distortions.
We find good agreement, provided the redshift grid is fine enough to resolve the rapid cooling of the highest-energy electrons.
Applying the validated pipeline to dark matter decaying to $e^+e^-$ pairs, we showed that the post-reionization contribution to the spectral distortion can be significant for several models: for masses $m_\mathrm{DM} \lesssim 7.2$~MeV, evaluated at existing CMB power spectrum limits, it is comparable in size to the contribution from the entire preceding range $4 < 1+z < 3000$ computed by \DH, while at higher masses it becomes subdominant but still non-negligible.
This indicates that analyses aiming to use future CMB spectral distortion measurements to detect or constrain such dark matter models cannot safely ignore the $1+z<4$ regime, and that the pipeline developed here fills a necessary gap in existing tools.

The methods described here are the first component of a broader effort to unify the treatment of exotic energy injection across all relevant redshifts and observables.
In \citetalias{paperII}, we combine this post-reionization module with \textsc{ExoCLASS}~\cite{Stocker:2018avm} and \DH~\cite{Liu:2019bbm,Liu:2023fgu,Liu:2023nct} into a single code package capable of computing both the CMB power spectrum and the spectral distortion for a given injection scenario, and in \citetalias{paperIII} we use this package to derive joint constraints on exotic energy injection from current and future CMB power spectrum and spectral distortion data.

Similar to \DH, the method developed here is still a homogeneous calculation and the only radiation field that we consider is the CMB.
At the late redshifts considered in this work, the formation of dark matter halos can boost the rate of dark matter annihilations and also lead to a spatially varying spectral distortion.
For this work, since we focus on the monopole, we will leave a detailed calculation of the latter effect to future work.
Within galaxies and galaxy clusters, which will also exist at such late redshifts, there will also be energy losses due to other radiation fields that can be significant and lead to inhomogeneous signals that are worthwhile of study in their own right.
Moreover, throughout this work we assume that inverse Compton scattering is dominantly off of the CMB, although at late times other radiation backgrounds will also be present.
While we consider these effects to be outside of the scope of present work, they are an interesting direction for future study.

Finally, it is natural to ask whether the treatment developed here could be extended to other fully ionized redshifts, e.g. before recombination.
Non-thermal spectral distortions resulting from exotic injections before recombination have previously been studied by e.g. Ref.~\cite{Acharya:2018iwh,Acharya:2019owx}.
At such high redshifts, the assumption that electrons cool quickly within a time step is again valid, so one could combine \DH's triangular solving method for electron energy deposition---which removes the need to track the spectrum of electrons propagating across time steps---with the processes tracked by the post-reionization treatment developed in this work.
We leave this as a direction for future study.

\vspace{5mm}

\section*{Acknowledgements}

We thank Julien Lavalle for his collaboration in the early stages of this work. We thank Junwu Huang for helpful comments pertaining to this work. This research was supported by the MIT International Science and Technology Initiatives (MISTI) Global Seed Funds [MIT-France Fund].
W.Q. is supported by the Simons Society of Fellows through Grant No. SFI-MPS-SFJ-00006250. 
V.P. is supported by funding from the European Research Council (ERC) under the European Union's HORIZON-ERC-2022 (grant agreement no.~101076865).  
V.P.\ acknowledges the European Union's Horizon Europe research and innovation programme under the Marie Sk\l odowska-Curie Staff Exchange grant agreement no.~101086085 -- ASYMMETRY.
TRS' work is supported by the Simons Foundation (Grant Number 929255, T.R.S) and by the U.S. Department of Energy, Office of Science, Office of High Energy Physics of U.S. Department of Energy under grant contract Number DE-SC0012567.  This research was  performed in part at the Aspen Center for Physics, which is supported by National Science Foundation grant PHY-2210452; TRS thanks the Center for their hospitality. 
During the initial stages of this work, TRS was supported in part by a Guggenheim Fellowship; the Edward, Frances, and Shirley B.~Daniels Fellowship of the Harvard Radcliffe Institute; and the Bershadsky Distinguished Fellowship of the Harvard Physics Department.
The authors acknowledge the use of Anthropic's Claude AI as a research-assistance tool for code development, plotting, data analysis, and text editing.  
The scientific ideas, analysis choices and interpretation of the results are those of the authors.

\appendix

\section{Other energy injection channels}

In the main text, we focused on dark matter decaying to $e^+ e^-$ pairs, since this is the channel where CMB spectral distortions have the greatest potential to search through new parameter space.
Here, we show comparison between the post-reionization calculation and \DH for other channels.

\begin{figure*}
    \centering
    \includegraphics[width=0.45\linewidth]{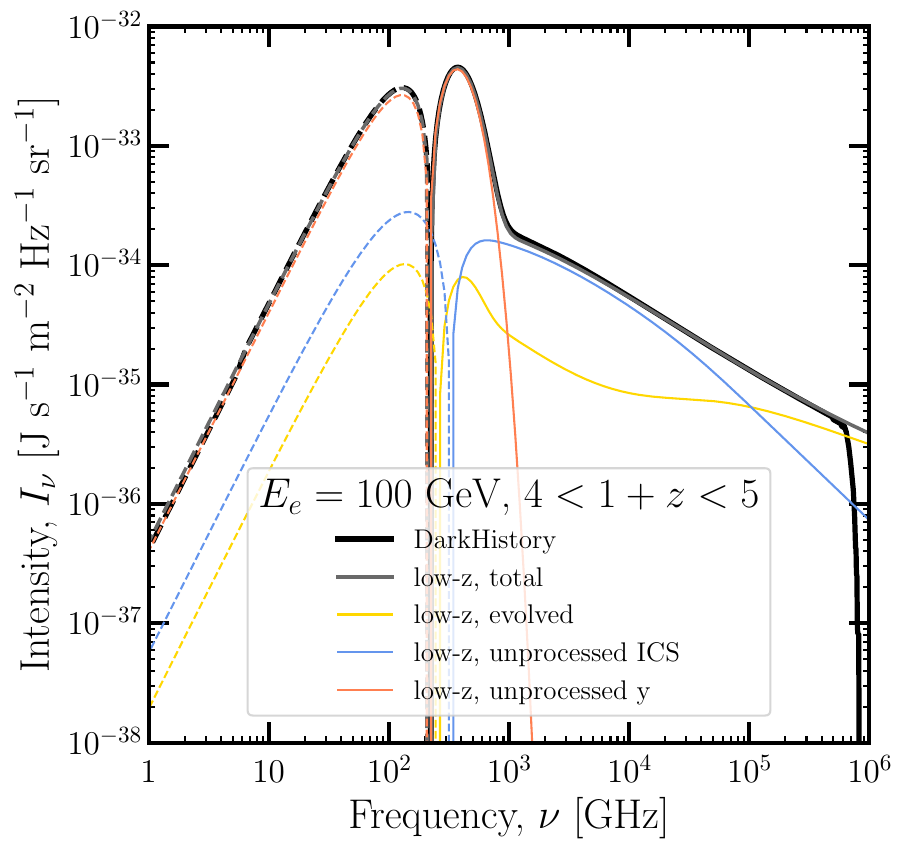}
    \includegraphics[width=0.45\linewidth]{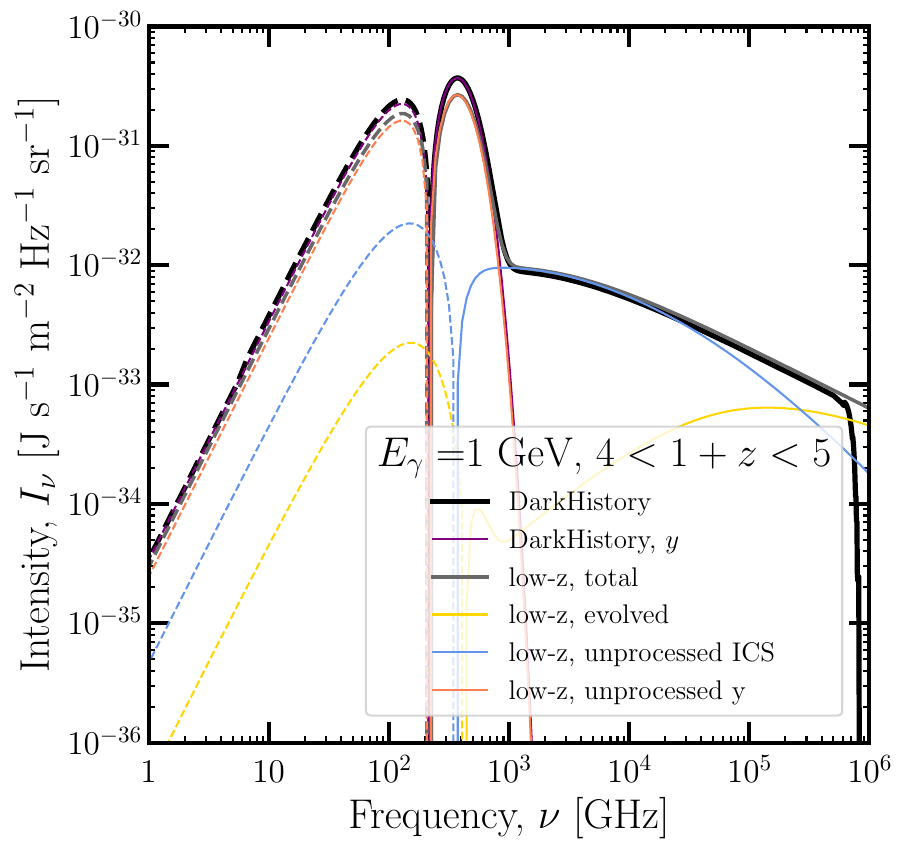}
    \caption{
        Similar to Fig.~\ref{fig:compare_z4-5}, but for different injection channels. 
        \textit{(Left)} Spectral distortion from $s$-wave annihilation into $e^+ e^-$ pairs, where the injected electrons have energies of $E_e = 100$~GeV.
        \textit{(Right)} Spectral distortion from decays to photon pairs, where the injected photons have energy $E_\gamma = 1$~GeV.
        The agreement of the full \DH calculation and the post-reionization method in both cases when including ``unprocessed" contributions shows that the new calculation is generally valid across different energy injection channels. 
    }
    \label{fig:compare_z4-5_other}
\end{figure*}
Fig.~\ref{fig:compare_z4-5_other} shows the spectral distortions between $4 < 1+z < 5$ from $s$-wave annihilation of dark matter into $e^+ e^-$ pairs, where the injected electrons have energies of $E_e = 100$~GeV, and dark matter decaying to photon pairs, where the injection photons have energies of $E_\gamma = 1$~GeV.
Similar to the case for decays in Fig.~\ref{fig:compare_z4-5}, the sum of the contributions from the post-reionization method and processing the remaining electrons at $1+z = 4$ through the \DH transfer functions results in the grey curve, which closely matches the \DH output for the spectral distortion shown in black.
This shows that the post-reionization calculation is valid across injection histories with different redshift dependences.
We reiterate that processing the electrons at $1+z = 4$ through the transfer functions is solely for the purpose of comparing to the \DH calculation---in reality, these electrons should deposit their energy later, and the most correct output for the spectral distortion at $1+z = 4$ is the post-reionization calculation (yellow curve) alone.

\bibliography{references}
\end{document}